\documentclass[aps,prl,reprint,superscriptaddress,nofootinbib,floatfix]{revtex4-2}

\usepackage{amsmath, amssymb}
\usepackage{graphicx}
\graphicspath{{figures/}}
\usepackage[usenames,dvipsnames]{xcolor}
\usepackage[hidelinks]{hyperref}

\newcommand{\beq}{\begin{equation}}
\newcommand{\eeq}{\end{equation}}

\newcommand{\cB}{\mathcal{B}}
\newcommand{\cW}{\mathcal{W}}
\newcommand{\cD}{\mathcal{D}}
\newcommand{\ct}{\hat\cB}
\newcommand{\cL}{\pounds}
\newcommand{\cE}{\mathcal{E}}
\newcommand{\cO}{\mathcal{O}}
\newcommand{\cA}{\mathcal{A}}

\begin{document}
\raggedbottom

\title{A positive metric for two-dimensional boundaries and defects}

\author{Kristan Jensen}
\affiliation{Department of Physics and Astronomy, University of Victoria, Victoria, BC V8W 3P6, Canada}
\email{kristanj@uvic.ca}

\date{\today}

\begin{abstract}
We consider quantum field theories obtained by deforming a conformal field theory (CFT) with a planar surface defect by relevant operators on the defect. We find two positive metrics on the space of couplings, analogues of the Zamolodchikov metric. With each comes a $b$-function that equals the $b$ central charge at fixed points, decreases along the renormalization group flow, and obeys a gradient formula on the space of couplings with respect to that metric, up to a curl. Our results also apply to 2+1-dimensional CFTs with a planar boundary.
\end{abstract}

\maketitle

\emph{Introduction.}
Renormalization group (RG) flows lose information about short distances. Monotonicity theorems make this precise through measures of degrees of freedom that decrease from the ultraviolet (UV) to the infrared (IR). These theorems constrain quantum field theories (QFTs) beyond perturbation theory. They can forbid limit cycles, rule out proposed flows and dualities, and organize the space of QFTs.

These theorems come in three strengths~\cite{Barnes:2004jj}. Given a measure $X$, the weak form is an inequality between the values of $X$ at the two fixed points, $X_{\rm UV}\geq X_{\rm IR}$. The strong form is the existence of an $X$-function of the couplings that equals $X$ at fixed points and decreases along the flow. The strongest form says that the RG flow is the gradient of an $X$-function with respect to a positive metric on the space of couplings. In $d=2$ Zamolodchikov proved a strong theorem for the central charge $c$~\cite{Zamolodchikov:1986gt}, with the metric $G_{IJ}\propto\langle\cO_I(x)\cO_J(0)\rangle$ at a fixed separation, positive by reflection positivity. The flow is a gradient up to an antisymmetric term~\cite{Osborn:1991gm,Friedan:2009ik}, which is nonzero with this metric~\cite{Freedman:2005wx}, but a change of scheme removes it in perturbation theory~\cite{Benfatto:2026lqx}. For $d=2$ CFTs with boundaries or defects, Friedan and Konechny proved the only known non-perturbative strongest theorem, for the boundary entropy $g$~\cite{Friedan:2003yc}. For line defects in any dimension the strong form holds~\cite{Cuomo:2021rkm}. In $d=4$ Jack and Osborn found an $a$-function and a positive metric, both in perturbation theory~\cite{Jack:1990eb,Osborn:1991gm}. Komargodski and Schwimmer proved the weak $a$-theorem with a dispersive sum rule~\cite{Komargodski:2011vj,Komargodski:2011xv}. Recently,~\cite{Hartman:2026nqa} derived a non-perturbative completion of the Jack-Osborn metric, non-negative by the averaged null energy condition (ANEC), giving a strong $a$-theorem. 

In this Letter we consider boundary CFTs in $d=3$, and CFTs with surface defects in $d\geq 3$, deformed by relevant operators on the defect while the bulk stays critical. The counterpart of $c$ is $b$, the coefficient of the Euler density in the defect's Weyl anomaly~\cite{Graham:1999pm,Henningson:1999xi,Schwimmer:2008yh}. The weak $b$-theorem was proved with a dilaton argument, giving~\cite{Jensen:2015swa}
\beq
\label{E:sumrule}
\Delta b\equiv b_{\rm UV}-b_{\rm IR}=3\pi\int d^2z\,|z|^2\,\langle\theta(z)\theta(0)\rangle_c\,,
\eeq
with $\theta$ the trace of the stress tensor localized on the defect. (For boundaries it was also proved with relative entropy~\cite{Casini:2018nym}.) Defining
\beq
\label{E:bZ}
b_Z(R)=b_{\rm UV}-3\pi\int_{|z|<R}d^2z\,|z|^2\,\langle \theta(z)\theta(0)\rangle_c
\eeq
gives a decreasing $b$-function and so a strong form of the $b$-theorem. There are other known monotonic functions for surface defects, from relative entropy~\cite{Casini:2023kyj} and from the entropy of spherical defects in perturbation theory~\cite{Shachar:2022fqk}. The authors of~\cite{Rodriguez-Gomez:2022gif,CarrenoBolla:2023vrv} found gradient formulas for surface defects in $d=6-\varepsilon$ scalar theories.

Varying $R$ tells us how $b_Z$ changes along an RG trajectory. We derive a gradient formula for the response of $b_Z$ to an arbitrary variation of the defect couplings, with the defect Zamolodchikov metric $R^4\langle\mathcal O_I(R)\mathcal O_J(0)\rangle_c$ and an antisymmetric term given by a curl. In conformal perturbation theory there is a choice of scheme that removes the curl while keeping the metric positive, putting this result on the same footing as the $c$-theorem. Zamolodchikov's $c$-function is built from a conserved two-dimensional stress tensor, which a defect does not usually have~\cite{Jensen:2015swa}, so we instead adapt the modern method in~\cite{Hartman:2026nqa}, which uses consistency conditions under Weyl rescalings. 

We also find a second positive metric, with its own $b$-function, obtained from the null momentum of the states created by the $\cO_I$. This second $b$-function allows us to quantify two ways for the defect to lose $b$, on the defect itself, as when a decoupled CFT on the defect flows, or to the bulk. We define ``detectors'' that collect null momentum parallel to the defect, and adapting the relative-entropy proof of the ANEC~\cite{Faulkner:2016mzt}, we argue that the momentum they collect between two scales is non-negative and bounded by the loss of $b$ between them, with the defect making up the difference. This in turn bounds the defect's share of the loss. We illustrate our results with examples. In one, a pinning flow in the large $N$ Gross-Neveu-Yukawa (GNY) model, our results fix the beta function along the whole flow.

\emph{Setup.}
The main goal of this Section is $C$, the second Weyl variation of the generating functional. At fixed points, it has a defect-localized contact term that measures $b$. Let the defect $\Sigma$ be the plane $y^i=0$ in Euclidean $\mathbb{R}^d$, with coordinates $(z^a,y^i)$, $a=1,2$ and $i=1,\dots,d-2$. Let $W=\ln Z_\Sigma-\ln Z_{\rm bulk}$ be the defect's contribution to the generating functional. (Throughout we work with planar defects. The extension to a 2+1-dimensional system with a flat boundary is immediate.) We assume reflection positivity and residual Lorentz invariance. We assume the local RG~\cite{Osborn:1991gm}, with the metric and the couplings $\lambda^I$ introduced below as the only sources. We consider flows that leave a UV defect fixed point along (marginally) relevant directions and approach an IR one along (marginally) irrelevant directions.

In curved space and at a defect fixed point, there can be an anomaly under Weyl rescaling $\delta g_{\mu\nu}=2\sigma g_{\mu\nu}$, localized on the defect~\cite{Graham:1999pm,Henningson:1999xi,Schwimmer:2008yh}, 
\beq
\label{E:anomaly}
\delta_\sigma W=\frac{1}{24\pi}\int_\Sigma\!d^2z\sqrt\gamma\sigma\Big(bR_\Sigma+d_1\mathring\Pi^\mu{}_{ab}\mathring\Pi_\mu{}^{ab}+d_2W_{ab}{}^{ab}\Big)\,,
\eeq
where $\gamma$ is the induced metric, $R_\Sigma$ its curvature, $\mathring\Pi^\mu{}_{ab}$ the traceless part of the second fundamental form $\Pi^\mu{}_{ab}$, and $W_{ab}{}^{cd}$ the tangential part of the bulk Weyl tensor. We have normalized $b$ so that a decoupled CFT on the defect, with central charges $c_L$ and $c_R$, has $b=(c_L+c_R)/2$. The coefficient $d_1$ is fixed by the two-point function of the displacement operator~\cite{Herzog:2017kkj,Herzog:2017xha}. The coefficient $d_2$ exists in $d\geq 4$ and is fixed by $\langle T_{\mu\nu}\rangle$~\cite{Lewkowycz:2014jia,Bianchi:2015liz,Jensen:2018rxu}. In $d=4$ there are two more terms allowed when parity is broken~\cite{Jensen:2018rxu}, although in Appendix~\ref{App:parity} we show that they are forbidden by defect conformal symmetry. Terms with normal derivatives of $\sigma$ can also appear, but local counterterms remove them~\cite{Henningson:1999xi,Schwimmer:2008yh}, and we work in that scheme.

Now deform by operators on the defect, $\delta S=\int_\Sigma d^2z\sqrt\gamma\,\lambda^I\cO_I$, with dimensionless couplings $\lambda^I$ at the renormalization scale $\kappa$, and beta functions $\beta^I=\kappa\,d\lambda^I/d\kappa$. The stress tensor trace is localized to the defect, $T^{\mu}{}_{\mu} = \theta\, \delta^{(d-2)}(y)$, with $\theta=\beta^I\cO_I$ at separated points. To measure $b$ along the flow we use Weyl rescalings of flat space, $g_{\mu\nu}=e^{2\omega(z)}\delta_{\mu\nu}$. They keep $\mathring\Pi^{\mu}{}_{ab}=0$ and the bulk conformally flat, so every term in \eqref{E:anomaly} but the first vanishes. Let $C(z)=\left.\frac{\delta^2W}{\delta\omega(z)\delta\omega(0)}\right|_{\omega=0}$, which at separated points equals $\langle\theta(z)\theta(0)\rangle_c$. At a fixed point \eqref{E:anomaly} implies $C(z)=-\tfrac{b}{12\pi}\partial^2\delta^{(2)}(z)$.

\emph{The $b$-function and the metric.}
Now consider a defect flow. Using that $C$ has a contact term $-\tfrac{b_{\rm UV}}{12\pi}\partial^2\delta^{(2)}(z)$,~\eqref{E:bZ} can be written as
\beq
\label{E:bZC}
b_Z(R)=-3\pi\int_{|z|<R}d^2z\,|z|^2\,C(z)\,.
\eeq
Then $b_Z(R)=b$ at a fixed point, and along a flow
\beq
\label{E:slope}
-\frac{db_Z}{d\ln R}=6\pi^2R^4C(R)\geq0\,,
\eeq
non-negative by reflection positivity. By~\eqref{E:sumrule}, $b_Z(\infty)=b_{\rm IR}$, so $b_Z$ interpolates between $b_{\rm UV}$ and $b_{\rm IR}$.

At $R=1/\kappa$, $b_Z$ is a function of the couplings $\lambda^I$ at the scale $\kappa$, and \eqref{E:slope} says how it changes along the flow. To find how it changes when the couplings move in other directions, we use the local RG~\cite{Osborn:1991gm}. Promote the $\lambda^I$ to functions on $\Sigma$, allow an arbitrary Weyl rescaling $\sigma$, and let the couplings run as $\delta_\sigma\lambda^I=\sigma\beta^I$. At two derivatives, Weyl invariance up to anomalies reads
\beq
\label{E:localRG}
\delta_\sigma W=\int_\Sigma d^2z\sqrt\gamma\,\big(\cA_1+\cA_2+\cA_3\big) + (\text{parity-odd})\,,
\eeq
where only $\cA_1$ will contribute to $C$,
\beq
\label{E:A123}
\begin{split}
\cA_1&=\tfrac{\sigma}{24\pi}\cB\,R_\Sigma-\tfrac\sigma2\chi_{IJ}\,\partial_a\lambda^I\partial^a\lambda^J-w_I\,\partial_a\sigma\,\partial^a\lambda^I\,,\\
\cA_2&=\tfrac{\sigma}{24\pi}\big(\cD_1\mathring\Pi^\mu{}_{ab}\mathring\Pi_\mu{}^{ab}+\cD_2W_{ab}{}^{ab}\big)\,,\\
\cA_3&=\sigma\big(e_1H^\mu H_\mu+e_2P^i{}_i\big)+f_1H^\mu\partial_\mu\sigma+f_2\nabla^2_\perp\sigma\,.
\end{split}
\eeq
There may also be parity-violating terms. A short calculation in Appendix~\ref{App:parity} shows that, even when present, they decouple from the analysis below. All coefficients in~\eqref{E:A123} are functions of the couplings. Here $H^\mu=\Pi^\mu{}_a{}^a$ is the mean curvature, $P_{\mu\nu}$ the bulk Schouten tensor, and $\nabla^2_\perp\sigma$ the trace of the bulk Hessian of $\sigma$ over the normal directions. By the Gauss equation, every other two-derivative quantity that can appear is a combination of these. The term $\cA_1$ has the form familiar for an intrinsically $d=2$ system~\cite{Osborn:1991gm}, while $\cA_2$ and $\cA_3$ depend on how the defect is embedded in the ambient spacetime. At a fixed point $\cB$, $\cD_1$ and $\cD_2$ reduce to $b$, $d_1$ and $d_2$ in \eqref{E:anomaly}. 

Now we impose consistency, namely that Weyl variations commute. We show in Appendix~\ref{App:details} that the conditions this imposes do not mix $\cA_1$, $\cA_2$ and $\cA_3$. The conditions on $\cA_3$ show that local counterterms can remove it everywhere along the flow, as they do at fixed points, and we extend the scheme of \eqref{E:anomaly} so that $\cA_3=0$. The term $\cA_2$ is made of Weyl-invariant densities, gives no condition, and vanishes on the rescalings $e^{2\omega(z)}\delta_{\mu\nu}$. So only $\cA_1$ contributes to $C$, and as in purely $d=2$ systems~\cite{Osborn:1991gm} its conditions give
\beq
\label{E:WZ}
\partial_I\ct=12\pi\big(\chi_{IJ}+\partial_Iw_J-\partial_Jw_I\big)\beta^J\,,\quad \ct=\cB+12\pi w_I\beta^I\,.
\eeq
Along a flow $\cD_1$ and $\cD_2$ are unconstrained and, as we show in Appendix~\ref{App:details}, depend on the scheme. So, of the anomaly coefficients, only $b$ extends to a function on coupling space that obeys a gradient formula.

Equation~\eqref{E:WZ} looks like a gradient formula with metric $12\pi\chi_{IJ}$, up to a curl, but at this stage $\ct$ is unrelated to $b_Z$ and the metric $\chi$ need not be positive. We can solve both of these problems at once by adding the finite counterterm $-\tfrac12\int_{\Sigma}d^2z\sqrt\gamma\,k_{IJ}\partial_a\lambda^I\partial^a\lambda^J$, with $k_{IJ}$ a particular function of the couplings. It shifts $\chi\to\chi+\cL_\beta k$, $w_I\to w_I+k_{IJ}\beta^J$ and $\ct\to\ct+12\pi k_{IJ}\beta^I\beta^J$, where $\cL_\beta$ is the Lie derivative along $\beta$. 

Following~\cite{Hartman:2026nqa}, we fix $k_{IJ}$ as a function of the couplings by requiring $\int_{|z|<1/\kappa}d^2z\,|z|^2\langle\cO_I(z)\cO_J(0)\rangle_c=0$, with contact terms included. The second moment $\int d^2z\,|z|^2(\cdots)$ removes $\delta$-function contact terms and keeps the $\partial^2\delta^{(2)}(z)$ contact term corresponding to $\chi_{IJ}$ in $\cA_1$. Since only $\cA_1$ contributes on the rescalings $e^{2\omega(z)}\delta_{\mu\nu}$, the contact identities that follow from it are those of Section~5 of~\cite{Hartman:2026nqa}, with $C$ in place of the two-point function of the trace. They give
\beq
\label{E:Bhat}
\ct=-3\pi\int_{|z|<R}\!d^2z\,|z|^2\Big(C(z)-\beta^I\beta^J\langle\cO_I(z)\cO_J(0)\rangle_c\Big)\,.
\eeq
In this scheme the second term vanishes at $R=1/\kappa$, so \eqref{E:bZC} gives $\ct=b_Z(1/\kappa)$, with $b_Z$ computed in the theory with couplings $\lambda^I$ at the scale $\kappa$.

The same scheme fixes the metric. Since it holds at every $\kappa$, the RG derivative $\kappa\partial_\kappa+\cL_\beta$ annihilates it,
\beq
\label{E:chiZ}
\begin{split}
0&=\big(\kappa\partial_\kappa+\cL_\beta\big)\int_{|z|<1/\kappa}\!d^2z\,|z|^2\langle\cO_I(z)\cO_J(0)\rangle_c
\\
&=4\chi_{IJ}-2\pi R^4\langle\cO_I(R)\cO_J(0)\rangle_c\,,\qquad R=1/\kappa\,.
\end{split}
\eeq
The first term in the second line comes from the change of the correlator at fixed $R$, which vanishes at separated points by the Callan-Symanzik equation, but picks up a contact term whose second moment is $4\chi_{IJ}$. The second term comes from changing the size of the disk. So $\chi_{IJ}=\tfrac\pi2G^Z_{IJ}$ with $G^Z_{IJ}=R^4\langle\cO_I(R)\cO_J(0)\rangle_c$, and \eqref{E:WZ} becomes
\beq
\label{E:metric}
\partial_Ib_Z=6\pi^2G^Z_{IJ}\beta^J+12\pi\big(\partial_Iw_J-\partial_Jw_I\big)\beta^J\,.
\eeq
$G^Z$ is the Zamolodchikov metric on defect couplings, and it is positive by reflection positivity. So, as claimed, $b_Z$ obeys a gradient flow with respect to a positive metric, up to a curl. Contracting with $\beta^I$ gives back \eqref{E:slope}. 

As for $c$ in two dimensions~\cite{Friedan:2009ik}, the curl vanishes when the flow depends on a single coupling, but it is generically present when there are several. It can be calculated near a fixed point in conformal perturbation theory. At leading order this needs only three-point functions of defect operators, so the calculation is the same as for $c$~\cite{Zamolodchikov:1987ti,Freedman:2005wx}. Within perturbation theory, we show in Appendix~\ref{App:details} that a further counterterm removes it while keeping the metric positive. Beyond perturbation theory, we argue in Appendix~\ref{App:details} that a local counterterm can remove the curl wherever $\beta\neq0$, but then we have no argument that the new metric is positive.

There is a simple geometric explanation why $\cA_1$, and so $b$, decouples from $\cA_2$ and $\cA_3$, the terms that know $\Sigma$ is a defect embedded in a higher-dimensional theory. We can develop consistency conditions for modified Weyl rescalings\footnote{Any Weyl factor that differs from this by terms of order $|y|^4$ near the defect will do.}
\beq
\label{E:family}
g_{\mu\nu}=e^{2\Omega}\delta_{\mu\nu}\,,\qquad \Omega=\omega(z)-\frac{|y|^2}4\,\delta^{ab}\partial_a\omega\,\partial_b\omega\,.
\eeq
On these metrics $C$ is still the second variation with respect to $\omega$, but $\cA_2$, $\cA_3$, and every two-derivative counterterm on the defect vanish, except the topological $\int\sqrt\gamma\,R_\Sigma$, and so \eqref{E:metric} holds. We uncover a deeper connection between this rescaling and conformal geometry in Appendix~\ref{App:details}.

\emph{Null momentum and detectors.}
Our second metric uses energy instead of overlaps. Let time be one of the directions along $\Sigma$, and let $H$ and $P$ be the total energy and the momentum along the defect, bulk included, with $Q=H-P$ the null momentum. The defect preserves boosts along $\Sigma$, so by the spectrum condition $Q\geq0$. The metric $G^Z$ is a matrix of overlaps, since with $|I_R\rangle=e^{-RH/2}(\cO_I-\langle\cO_I\rangle)|0\rangle$, we have $G^Z_{IJ}=R^4\langle I_R|J_R\rangle$. The derivative of the overlap with respect to $R$, at fixed couplings and fixed $\kappa$, is a matrix element of $Q$, since $\partial_R\langle I_R|J_R\rangle=-\langle I_R|H|J_R\rangle=-\langle I_R|Q|J_R\rangle$. Here $P$ drops out by boost invariance on $\Sigma$ and because the $\cO_I$ are scalars. To trade the overlap for its $R$-derivative, we shift the scheme by a second counterterm with the same form as before, but with $k'_{IJ}=\tfrac\pi8G^Z_{IJ}$. This shifts $\ct$ by $\tfrac{3\pi^2}2G^Z_{IJ}\beta^I\beta^J=\tfrac{3\pi^2}2R^4C(R)$, and $\chi_{IJ}$ by $\tfrac\pi8\cL_\beta G^Z_{IJ}$. By the Callan-Symanzik equation, $\cL_\beta$ acts on $R^4\langle\cO_I(R)\cO_J(0)\rangle_c$ as $-R\partial_R$ at fixed couplings and fixed $\kappa$. The new $\chi_{IJ}$ is $\chi^E_{IJ}=\tfrac\pi8(4-R\partial_R)G^Z_{IJ}=\tfrac\pi2G^E_{IJ}$, with
\beq
\label{E:bE}
b_E=b_Z+\frac{3\pi^2}2R^4C(R)\,,\quad G^E_{IJ}=\frac{R^5}4\langle I_R|Q|J_R\rangle\succeq0\,.
\eeq
Then \eqref{E:metric} holds with $(b_E,G^E)$ in place of $(b_Z,G^Z)$, and a different curl. At a fixed point $G^E_{IJ}=\tfrac14(\Delta_I+\Delta_J)G^Z_{IJ}$, with $\Delta_I$ the dimension of $\cO_I$. Contracting with $\beta^I$ and integrating over $R$ gives 
\beq
\label{E:DeltabQ}
\Delta b=\frac{3\pi^2}{2}\int_0^\infty dR\,R^4\langle\psi_R|Q|\psi_R\rangle\,,
\eeq
 with $|\psi_R\rangle=\beta^I|I_R\rangle$ the state created by $\theta$. So the loss of $b$ is a weighted sum of null momenta. 

This form gives us a physical payoff. With $u$ a null coordinate parallel to the defect, $Q=\int d^{d-2}y\int du\,T_{uu}$ is an integral over a null plane parallel to $\Sigma$, including the defect. Writing $Q$ this way allows us to ask how much of $\Delta b$ comes from the defect and how much from the bulk. For example, if the defect contains a decoupled two-dimensional CFT and only that CFT flows, $T_{uu}$ vanishes away from $\Sigma$ in the states $|\psi_R\rangle$ and the defect carries all of $Q$. Or it can reach the bulk. To measure the second, consider a ``detector'' with profile $0\leq f(y)\leq1$ supported away from $\Sigma$, which collects $\cE[f]=\int d^{d-2}y\,f(y)\int du\,T_{uu}$ along null rays parallel to $\Sigma$. Adapting the relative-entropy proof of the ANEC~\cite{Faulkner:2016mzt}, we argue in Appendix~\ref{App:detectors} that $0\leq\cE[f]\leq Q$ as operators. The lower bound is the ANEC for light rays parallel to the defect. Then
\beq
\label{E:detector}
0\leq\frac{3\pi^2}2\int_{R_1}^{R_2}dR\,R^4\langle\psi_R|\cE[f]|\psi_R\rangle\leq b_E(R_1)-b_E(R_2)\,,
\eeq
so the energy that reaches the detector over the scales from $R_1$ to $R_2$ is bounded by the loss of $b$ over the same scales. The detectors therefore also bound how much $b$ the defect loses on its own. The defect loss over the same range is also non-negative and at most $b_E(R_1)-b_E(R_2)$ minus the reading of any detector. In our free scalar example below $b$ is lost entirely to the bulk. We expect that there are examples, perhaps the GNY one below, where a finite but incomplete share of the null momentum reaches the bulk. In a related observation, the authors of~\cite{Diatlyk:2026xqh} found that $b$ at fixed points can be measured away from the defect.

\emph{Examples.}
\begin{figure}[t]
\includegraphics[width=\columnwidth]{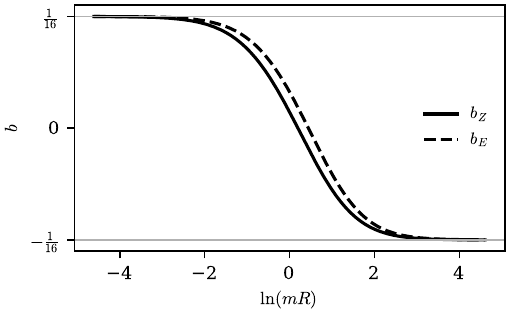}
\caption{The $b$-functions $b_Z$ and $b_E$ of \eqref{E:robin} along the boundary flow of the free scalar.}
\label{F:flows}
\end{figure}
We study three examples here. We give some more details in Appendix~\ref{App:examples}, including a fourth holographic example.

The first is a $d=3$ free scalar with a boundary at $y= 0$. The UV is a boundary CFT with a Neumann boundary condition and $b_{\rm UV} = \tfrac{1}{16}$. Deforming by a boundary mass term $\tfrac m2\int d^2z\,\phi^2$, it flows to an IR boundary CFT with a Dirichlet condition and $b_{\rm IR}=-\tfrac1{16}$~\cite{Nozaki:2012qd,Jensen:2015swa}. The boundary propagator is $1/(|p|+m)$, and
\beq
\label{E:robin}
\begin{split}
b_Z&=\frac1{16}-\frac34\int_0^{mR}ds\,sF(s)^2\,,\\
b_E&=b_Z+\frac3{16}\big(mR\,F(mR)\big)^2\,,
\end{split}
\eeq
with $F(x)=\int_0^\infty du\,u\,e^{-xu}(1+u^2)^{-3/2}$. We plot these $b$-functions in Fig.~\ref{F:flows}. In the states $|\psi_R\rangle$ the bulk carries all of $Q$, so a detector that covers the whole bulk picks up all of $\Delta b$.

Our other examples are slow flows along lines of fixed points of large $N$ theories in $d=3$, labeled by $\mu$ and lifted at order $1/N$. With one coupling, \eqref{E:metric} is \eqref{E:slope} written on coupling space, $\partial_\mu b_Z=6\pi^2G^Z_{\mu\mu}\beta^\mu$, so these examples test neither the curl nor how $b_Z$ changes off the flow. If $b_Z$ is the $b$-anomaly $b(\mu)$ of the point the flow has reached, as one expects for a slow flow, any two of $b(\mu)$, $G^Z_{\mu\mu}$ and $\beta^\mu$ fix the third. Krishnan and Metlitski computed $G^Z_{\mu\mu}$ and $\beta^\mu$ for a slow flow between conformal interfaces in the $d=3$ critical $O(N)$ model, and with them the sum rule reproduced their direct calculation of $\Delta b=\tfrac18$~\cite{Krishnan:2023cff}. Integrating \eqref{E:metric} along the line instead gives
\beq
\label{E:ON}
b_Z(\mu)=-2\left(\mu^2-\tfrac14\right)^2+O(1/N)\,,
\eeq
from $\mu=\tfrac12$ in the UV to $\mu=0$ in the IR. Between the ends it predicts $b(\mu)$, which has not been computed.

We also consider the GNY model with $N\gg 1$ Majorana fermions and pin its scalar on a plane with the coupling $h_m\int_\Sigma\partial_y\phi$. The authors of~\cite{Diatlyk:2026gab} proposed that this flows from the transparent defect in the UV to a factorizing boundary condition together with $N$ decoupled chiral Majorana fermions on the wall. At large $N$ these endpoints are joined by an approximate line of fixed points labeled by $\mu$, from $\mu=0$ in the UV to $\mu=\tfrac12$ in the IR, along which~\cite{Diatlyk:2026gab} computed $b(\mu)=-2\mu^2(1+\mu)^2+O(1/N)$ from the free energy, so that $\Delta b=\tfrac98$, as well as $G^Z_{\mu\mu}=N(1-4\mu^2)/(16\cos^2\pi\mu)$. From these \eqref{E:metric} predicts the beta function along the whole line,
\beq
\label{E:GNYbeta}
\beta^\mu=-\frac{32}{3\pi^2N}\,\frac{\mu(1+\mu)\cos^2\pi\mu}{1-2\mu}+O(1/N^2)\,.
\eeq
We confirm this prediction with a direct computation, which we present in Appendix~\ref{App:examples}. This beta function encodes the flow at the endpoints. At $\mu=0$, \eqref{E:GNYbeta} gives the pinning operator $\partial_y\phi$ the dimension $1+\Delta_\phi$, with $\Delta_\phi$ the known large $N$ dimension of $\phi$~\cite{Iliesiu:2015qra}, and at $\mu=\tfrac12$ it gives the boundary fermion the anomalous dimension $2/N$.\footnote{This agrees with~\cite{Diatlyk:2026eta}. Eq.~(IV.3) of~\cite{Diatlyk:2026gab}  reports $1/(2N)$, a slip in converting to Majorana fermions, which we noticed because \eqref{E:metric} gives $2/N$.} The proposed IR endpoint has $N$ decoupled chiral fermions on the wall, which contribute $N/4$ to $b$. The nucleation of gapless modes on the defect seems at odds with our statement that $b$ is lost both in the bulk and on the defect. In the picture of~\cite{Diatlyk:2026gab}, however, they are not new degrees of freedom but bulk fermions bound to the wall, like the zero modes on an interface where a 2+1-dimensional fermion mass changes sign. The factorizing boundary condition contributes negatively, $-N/4$, to $b$ and indeed $b$ vanishes at order $N$ along the line of fixed points~\cite{Diatlyk:2026gab}, so at that order the edge modes cost nothing. The loss of $b$, and its split between the defect and the bulk, arise at order one, where the line is lifted.

\emph{Discussion.}
Roughly, our results hold because the terms in the local RG that know that $\Sigma$ is a defect, rather than an intrinsically two-dimensional system, drop out of the flow of $b$. We expect the same for four-dimensional boundaries and defects~\cite{Chalabi:2021jud,Wang:2021mdq}. In Appendix~\ref{App:details} we extend the construction of \eqref{E:family} to four-dimensional defects, with $\Omega$ fixed through order $|y|^4$. On these backgrounds we argue that every term in the local RG of a four-dimensional defect reduces to one of an intrinsically four-dimensional theory, so that the defect's $a$, which obeys a weak $a$-theorem~\cite{Wang:2021mdq}, also obeys the Jack-Osborn gradient formula. We conjecture that, as for four-dimensional QFTs~\cite{Hartman:2026nqa}, there is a positive, non-perturbative completion of this metric. For QFTs, positivity comes from the ANEC, through the response to a null deformation of the metric. For a defect this response also depends on how the deformation continues into the bulk, making this conjecture non-trivial.

It would be nice to revisit the $F$-theorem in $d=3$~\cite{Myers:2010xs,Myers:2010tj,Jafferis:2011zi,Klebanov:2011gs,Casini:2012ei} and its counterpart for three-dimensional boundaries and defects~\cite{Estes:2014hka,Gaiotto:2014gha,Kobayashi:2018lil,Casini:2023kyj}, and to ask whether they too come with a positive metric. What is missing is a common footing. The $a$-type anomalies, $F$, and their counterparts for boundaries are all encoded in the entanglement entropy across a sphere in the vacuum, which maps to a thermal entropy on hyperbolic space~\cite{Casini:2011kv}, also in the presence of a boundary or defect~\cite{Jensen:2013lxa}. (For defects of higher codimension the entanglement entropy also involves $d_2$~\cite{Jensen:2018rxu,Kobayashi:2018lil}.) So thermal physics on hyperbolic space is a candidate. Is there a positive metric there, with each monotonicity theorem a form of local thermodynamic stability?

\emph{Acknowledgments.}
We thank T.~Hartman, C.~Herzog, Z.~Komargodski, A.~O'Bannon, and Y.~Wang for discussions. KJ was supported in part by an NSERC Discovery grant. The derivations on which this Letter is based were developed with the help of AI assistants (ChatGPT Astra 6.2 and Claude Opus 5.5), which also checked the computations, performed numerics, suggested edits to the text, and developed the agentic verification package submitted with the manuscript, along with its summary, Appendix~\ref{App:checks}.

\appendix
\section{Supporting details}
\label{App:details}

This Appendix gives the steps that the main text omits. Appendices~\ref{App:parity}--\ref{App:examples} give more detail, and Appendix~\ref{App:checks} lists the scripts that check each result.

\emph{Consistency.} To linear order in $\sigma$,
\beq
\label{E:weylvar}
\begin{split}
\delta_\sigma\big(\sqrt\gamma R_\Sigma\big)&=-2\sqrt\gamma\,\nabla^2_\Sigma\sigma\,,\\
\delta_\sigma\big(\sqrt\gamma\,\mathring\Pi^2\big)&=\delta_\sigma\big(\sqrt\gamma W_{ab}{}^{ab}\big)=0\,,\\
\delta_\sigma\big(\sqrt\gamma H^\mu H_\mu\big)&=-4\sqrt\gamma H^\mu\partial_\mu\sigma\,,\\
\delta_\sigma\big(\sqrt\gamma P^i{}_i\big)&=-\sqrt\gamma\,\nabla^2_\perp\sigma\,,
\end{split}
\eeq
with $\Pi^\mu{}_{ab}$ the normal part of $\nabla_a\partial_bX^\mu$. The variations of $\sqrt\gamma H^\mu\partial_\mu\sigma_1$ and $\sqrt\gamma\nabla^2_\perp\sigma_1$ under $\sigma_2$ are symmetric in $\sigma_1$ and $\sigma_2$. The consistency conditions arise from antisymmetrizing two variations of \eqref{E:localRG} and demanding that the result vanishes. Doing so for $\cA_1$ gives \eqref{E:WZ}, $\cA_2$ gives nothing, and $\cA_3$ gives
\beq
\label{E:normal}
4e_1=-\beta^I\partial_If_1\,,\qquad e_2=-\beta^I\partial_If_2\,.
\eeq
Adding the counterterm $\int d^2z\sqrt\gamma\,(\ell_1H^\mu H_\mu+\ell_2P^i{}_i)$ shifts the coefficients in $\cA_3$ as $e_1\to e_1+\beta^I\partial_I\ell_1$, $f_1\to f_1-4\ell_1$, $e_2\to e_2+\beta^I\partial_I\ell_2$ and $f_2\to f_2-\ell_2$. Choosing $\ell_1=f_1/4$ and $\ell_2=f_2$ sets $f_1=f_2=0$, and then \eqref{E:normal} sets $e_1=e_2=0$. The coefficients $\cD_1$ and $\cD_2$ in $\cA_2$ are unconstrained along a flow, and the counterterms $\int d^2z\sqrt\gamma\,(\ell_3\mathring\Pi^\mu{}_{ab}\mathring\Pi_\mu{}^{ab}+\ell_4W_{ab}{}^{ab})$, with $\ell_3$ and $\ell_4$ functions of the couplings, shift them by $24\pi\beta^I\partial_I\ell_3$ and $24\pi\beta^I\partial_I\ell_4$. So away from fixed points their values depend on the scheme.

\emph{Removing the curl.} A counterterm with $k_{IJ}$, together with $\tfrac12\int\sqrt\gamma\,hR_\Sigma$ for a function $h$ of the couplings, removes the curl if
\beq
\label{E:killcurl}
k_{IJ}\beta^J=\partial_Ih-w_I\,,
\eeq
since then the new $w_I$ is $\partial_Ih$, which the second counterterm removes without changing $\ct$. Near a fixed point with non-resonant dimensions $\Delta_I=2-y_I$, in conformal perturbation theory with analytic regularization, $\beta^I=-y_I\lambda^I$ and $w_I$ is analytic, with a curl that starts at first order in the couplings. Then $k_{IJ}=\partial_I\phi_J+\partial_J\phi_I$ gives $k_{IJ}\beta^J=\partial_I(\beta^J\phi_J)+(y_I+\beta^J\partial_J)\phi_I$, and on a monomial $\prod_K(\lambda^K)^{n_K}$ of degree two or more in $\phi_I$ the operator $y_I+\beta^J\partial_J$ is $y_I-\sum_Kn_Ky_K\neq0$, while $h$ absorbs the part of $w_I$ of lower order, which has no curl. So \eqref{E:killcurl} can be solved order by order, with $k_{IJ}$ of first order in the couplings, and the new metric $\chi+\cL_\beta k$ stays positive near the fixed point. This needs the curl to be analytic in the couplings, which fails when some $\Delta_K\leq1$, where the integrals of conformal perturbation theory diverge at large distance and expectation values that are not analytic in the couplings can dominate the curl. Away from fixed points, wherever $\beta\neq0$, $k=(u\beta^T+\beta u^T)/|\beta|^2-(u\cdot\beta)\beta\beta^T/|\beta|^4$ with $u=dh-w$ solves \eqref{E:killcurl}, but nothing then controls the sign of the new metric.

\emph{Modified Weyl rescalings.} The metrics $e^{2\Omega}\delta_{\mu\nu}$ with $\Omega$ in \eqref{E:family}, and for $p=4$ with
\begin{align}
\begin{split}
\label{E:family4d}
\Omega&=\omega-\frac{|y|^2}4(\partial\omega)^2
\\
&\quad+\frac{|y|^4}{32}\left(4\,\partial_a\omega\,\partial_b\omega\,\partial_a\partial_b\omega-\big((\partial\omega)^2\big)^2\right)\,,
\end{split}
\end{align}
and flat contractions, solve the same problem for $p=2$ and $p=4$. Away from a $p$-dimensional planar defect, flat space is $\rho^2(g_{\mathbb{H}^{p+1}}+g_{\mathbb{S}^{d-p-1}})$, with $\rho=|y|$ and $g_{\mathbb{H}^{p+1}}=(dz^adz^a+d\rho^2)/\rho^2$. The defect is the conformal boundary of $\mathbb{H}^{p+1}$. So $e^{2\Omega}\delta$ is $r^2(g_{\mathbb{H}^{p+1}}+g_{\mathbb{S}^{d-p-1}})$ with $r=\rho e^\Omega$, and $r$ is a geodesic defining function, $|dr|^2=1$ in the metric $e^{2\Omega}\delta$, if and only if $2\partial_\rho\Omega+\rho|\partial\Omega|^2=0$. Demanding $\Omega=\omega$ on the defect, \eqref{E:family} and \eqref{E:family4d} solve this through order $\rho^2$ and $\rho^4$, respectively. A change of $\omega$ is a change of representative of the conformal boundary, under which geodesic defining functions change by a Weyl factor~\cite{Graham:1999jg}. On these metrics the induced metric is $\gamma_{ab}=e^{2\omega}\delta_{ab}$, the defect is totally geodesic with a flat normal bundle, and the bulk is conformally flat.

For $p=2$ this is what the local RG needs. Since the defect is totally geodesic, the $\mathcal{D}_1$ term and $H^\mu$ vanish, and since the bulk is conformally flat, so does the $\mathcal{D}_2$ term. On the defect, the bulk Schouten tensor $P_{\mu\nu}$ has no normal components and $P^a{}_a=\tfrac12R_\Sigma$. Every two-derivative counterterm is then a multiple of $\int\sqrt\gamma\,R_\Sigma$, which is topological and does not contribute to $C$; a tension term gives only a $\delta$-function contact, which is removed by the second moment. Performing a small Weyl rescaling $\omega\to\omega + \sigma(z)$ on the defect shifts $\Omega\to \Omega + \hat{\sigma}$ with $\hat\sigma=\sigma-\tfrac12|y|^2\partial\omega\cdot\partial\sigma$ near $\Sigma$. Its normal gradient vanishes on $\Sigma$, and so does $\nabla_i\nabla_j \hat{\sigma}$. So the $f_1$ and $f_2$ terms vanish too, and two successive variations commute. 

\emph{Four-dimensional defects.} For a defect metric $\gamma_{ab}$ that is not conformally flat, replace $g_{\mathbb{H}^{p+1}}$ by the Poincar\'e-Einstein metric with conformal boundary $[\gamma]$. Then, near a boundary,
\beq
\label{E:FG}
g=dr^2+\gamma_{ab}-r^2P_{ab}+r^4\big(\tfrac14P_{ac}P^c{}_b+N_{ab}\big)+O(r^5)\,,
\eeq
with $P_{ab}$ the Schouten tensor of $\gamma$ and the traceless $N_{ab}$ undetermined for $p=4$. When the Bach tensor of $\gamma$ is nonzero, an Einstein metric also has a term $r^4\ln r$~\cite{Fefferman:2007rka}; we drop it, since nothing below uses the Einstein condition. Near a defect of higher codimension $r=|y|$ and $dr^2$ becomes $dy^idy^i$. On these metrics the defect is totally geodesic with a flat normal bundle, and on it $P_{rr}=P_{ra}=W_{rarb}=0$, $P_{ab}$ and $W_{abcd}$ are those of $\gamma$, and $\nabla_r\nabla_rP_{rr}=0$. No four-derivative scalar depends on $N_{ab}$, which has dimension four and is traceless. Every term in the four-derivative local RG of the defect is then a covariant function of $\gamma$, the couplings and $\sigma$, and a Weyl rescaling of $\gamma$ is a Weyl rescaling of $g$ up to a diffeomorphism and a change of $N_{ab}$. So on these backgrounds the local RG of a four-dimensional defect is that of an intrinsically four-dimensional theory on any metric. Terms of type B reduce to the Weyl-squared density. They vanish on the conformally flat metrics, which are Weyl rescalings of flat space, and the Euler density does not vanish there. So the coefficient of the Euler density is the defect's $a$, and the Jack-Osborn gradient formula follows from the Weyl consistency conditions~\cite{Jack:1990eb,Osborn:1991gm}. 

The argument of~\cite{Hartman:2026nqa} for positivity does not carry over directly. Its positive quantity is the response to a null deformation of the metric. Here \eqref{E:FG} fixes the bulk metric only through fourth order in $r$, and changing it farther from the defect by $\delta g_{\mu\nu}$ changes the mixed response by $\int d^dx\,\delta g_{\mu\nu}\langle\cO_IT^{\mu\nu}\cO_J\rangle_c$, which can be of either sign. A proof of positivity would need to prescribe an extension, compatible with the local RG, under which the response is a positive combination of light-ray operators.

\section{Parity-odd terms}\label{App:parity}

This Appendix shows that terms odd under reflections change none of our results. Along a flow, in a scheme we choose, they vanish on the rescalings $e^{2\omega(z)}\delta_{\mu\nu}$, and so change neither $C$ nor \eqref{E:metric}. At a fixed point in $d=4$, the two odd terms allowed by consistency~\cite{Jensen:2018rxu} are forbidden by the defect conformal Ward identities.

\emph{Along a flow.} Without parity, $\delta_\sigma W$ in \eqref{E:localRG} can also contain terms with one $\epsilon^{ab}$ or, in $d=4$, one $\epsilon_{ij}$. At two derivatives they are $\tilde\cA_1+\tilde\cA_2+\tilde\cA_3$, with
\beq
\label{E:Aodd}
\begin{split}
\tilde\cA_1&=\sigma\tilde\chi_{IJ}\,\epsilon^{ab}\partial_a\lambda^I\partial_b\lambda^J+\tilde w_I\,\epsilon^{ab}\partial_a\sigma\,\partial_b\lambda^I\,,\\
\tilde\cA_2&=\tfrac{\sigma}{24\pi}\epsilon^{ab}\big(\tilde\cB R^N_{ab}+\tilde\cD_1\epsilon_{ij}\mathring\Pi^i{}_{ac}\mathring\Pi^j{}_b{}^c\big)\,,\\
\tilde\cA_3&=\tilde f\,\epsilon_{ij}H^i\partial^j\sigma\,,
\end{split}
\eeq
where $\tilde\chi_{IJ}$ is antisymmetric and $R^N_{ab}$ is the curvature of the normal bundle. The last two lines exist only for $d=4$. The Ricci equation relates the third odd density of~\cite{Jensen:2018rxu}, built from the bulk Weyl tensor, to the two in $\tilde\cA_2$. A Weyl rescaling is even under reflections, so the consistency conditions decouple into even and odd parts. Integrating the $\tilde w_I$ term in $\tilde\cA_1$ by parts turns it into the $\tilde\chi_{IJ}$ term, with $\tilde\chi_{IJ}$ shifted by $-\tfrac12(\partial_I\tilde w_J-\partial_J\tilde w_I)$, so we can set $\tilde w_I=0$. The consistency conditions then require $\tilde\chi_{IJ}\beta^J=0$. Wherever $\beta\neq 0$, we can work in a scheme that sets $\tilde{\chi}_{IJ}=0$ by tuning the counterterm $\int d^2z\,\zeta_{IJ}\epsilon^{ab}\partial_a\lambda^I\partial_b\lambda^J$, with $\zeta_{IJ}$ antisymmetric. It shifts $\tilde\chi_{IJ}$ by $\beta^K(\partial_K\zeta_{IJ}+\partial_I\zeta_{JK}+\partial_J\zeta_{KI})$. Assuming $\beta\neq 0$, choose coordinates on coupling space with $\beta=\partial/\partial\lambda^1$. Then $\tilde\chi$ has no components along $\lambda^1$, and a $\zeta$ with no components along $\lambda^1$ and $\partial_1\zeta_{IJ}=-\tilde\chi_{IJ}$ removes it.

The densities in $\tilde\cA_2$ are Weyl invariant, so they are automatically consistent. The counterterms $\int d^2z\sqrt\gamma\,\epsilon^{ab}(\tilde\ell_1R^N_{ab}+\tilde\ell_2\epsilon_{ij}\mathring\Pi^i{}_{ac}\mathring\Pi^j{}_b{}^c)$ shift $\tilde\cB$ and $\tilde\cD_1$ by $24\pi\beta^I\partial_I\tilde\ell_1$ and $24\pi\beta^I\partial_I\tilde\ell_2$, so along a flow these coefficients depend on the scheme. Consistency sets $\tilde f=0$ in $\tilde\cA_3$. The term $\tilde\cA_2$ vanishes on our backgrounds $e^{2\omega(z)}\delta_{\mu\nu}$. Then, as claimed, in this scheme and on this family of backgrounds all of the $\tilde{\cA}_i$ vanish.

\emph{At fixed points.} There $\tilde\cA_2$ becomes
\beq
\label{E:oddanomaly}
\delta_\sigma W\supset\frac1{24\pi}\int_\Sigma d^2z\sqrt\gamma\,\sigma\,\epsilon^{ab}\big(\tilde b\,R^N_{ab}+\tilde d_1\epsilon_{ij}\mathring\Pi^i{}_{ac}\mathring\Pi^j{}_b{}^c\big)\,.
\eeq
Both terms pass the Weyl consistency conditions~\cite{Jensen:2018rxu}, but here we show they are inconsistent with the defect conformal Ward identities. A conformal transformation that preserves the flat defect, with Weyl factor $\sigma_\xi$, acts on the sources, a metric perturbation $h_{\mu\nu}$ and a transverse displacement $X^i$ of the defect. It changes $W$ only by the anomaly, minus the Weyl variation given by \eqref{E:anomaly} and \eqref{E:oddanomaly} with $\sigma=\sigma_\xi$. Order by order in the sources this relates correlators of $T_{\mu\nu}$ and of the displacement operator $D^i$ to the anomaly coefficients, as it does for $d_1$ and $d_2$. Around flat space with a flat defect, both odd densities are total derivatives along $\Sigma$ at first order in $h_{\mu\nu}$ and at second order in $X^i$. At first order in $h$, for instance, the normal connection is $A_b=\tfrac12\epsilon_{ij}\partial_jh_{ib}$ on $\Sigma$, with $R^N_{ab}=\partial_aA_b-\partial_bA_a$. So dilatations, for which $\sigma_\xi$ is constant, do not see them at these orders, which is why the authors of~\cite{Jensen:2018rxu} found that they do not appear in $\langle T_{\mu\nu}\rangle$ or in $\langle D^iD^j\rangle$. A special conformal transformation along $\Sigma$, however, has $\sigma_\xi=2b_az^a$, which varies along $\Sigma$, and $\int\sigma_\xi\,\epsilon^{ab}\partial_aV_b=-2\int\epsilon^{ab}b_aV_b$. So its Ward identity requires a part of $\langle T_{\mu\nu}\rangle$ odd under reflections and proportional to $\tilde b$, at first order in $h$, and an odd part of $\langle D^iD^j\rangle$ proportional to $\tilde b+\tilde d_1$, at second order in $X$. Neither exists. The only odd structure for $\langle T_{ij}\rangle$ is $(y_i\tilde y_j+y_j\tilde y_i)/|y|^6$, with $\tilde y_i=\epsilon_{ij}y^j$, and it is not conserved, nor is the only odd contact term, $(\epsilon_{ik}\partial_k\partial_j+\epsilon_{jk}\partial_k\partial_i)\delta^{(2)}(y)$. An odd kernel $\epsilon_{ij}g(z)$ for $\langle D^iD^j\rangle$ must have $g$ even, by a rotation by $\pi$ in the plane of $\Sigma$, and then drops out of $W$. So $\tilde b=\tilde d_1=0$ for every conformal surface defect.

These identities need the vacuum to be invariant under special conformal transformations, which move the point at infinity of $\Sigma$, so that nothing comes from infinity. An example that is not invariant is a linear dilaton on $\Sigma$ coupled to the normal curvature, with action $\tfrac1{8\pi}\int\sqrt\gamma\,[(\partial\phi)^2+2VR_\Sigma\phi]-\tfrac{iq}{4\pi}\int\sqrt\gamma\,\phi\,\epsilon^{ab}R^N_{ab}$, which has $\tilde b=-12iqV$.

\section{Null momentum and detectors}\label{App:detectors}

The main goal of this Appendix is \eqref{E:detector}. 

\paragraph{Endpoints.} First we show that $b_E$ has the same endpoints as $b_Z$, which \eqref{E:DeltabQ} needs. By reflection positivity, $C(r)$ is a sum of decaying exponentials $e^{-rE_n}$ with positive coefficients, so it decreases with $r$. Then $\int_{R/2}^Rdr\,r^3C(r)\geq C(R)\int_{R/2}^Rdr\,r^3=\tfrac{15}{64}R^4C(R)$. The left side vanishes as $R\to0$ and as $R\to\infty$ because \eqref{E:sumrule} converges. So $R^4C(R)$ vanishes at both ends, and by \eqref{E:bE} $b_E$ has the same endpoints as $b_Z$.

\paragraph{Detectors.} We work in Lorentzian signature $(-+\cdots+)$, with $t,x$ along $\Sigma$, and let $u=(t+x)/2$ and $v=(t-x)/2$. A cut $u=\gamma(y)$ of the null plane $v=0$ bounds the region whose causal domain contains the part of the plane with $u>\gamma(y)$. For $\gamma=0$ it is the right wedge, whose modular flow is the boost in the $(t,x)$ plane, which preserves the defect. Let $\hat K_\gamma$ be the full vacuum modular Hamiltonian of this region, that of the region minus that of its complement. For $0\leq f\leq1$ of compact support away from $y=0$, the regions for the cuts $\epsilon$, $\epsilon f$ and $0$ are nested, and monotonicity of relative entropy orders their full modular Hamiltonians,
\beq
\label{E:nest}
0\leq\hat K_0-\hat K_{\epsilon f}\leq\hat K_0-\hat K_\epsilon=2\pi\epsilon Q\,.
\eeq
The equality holds because the region for the cut $\epsilon$ is the wedge translated by $\epsilon$ along $u$. On the null plane the vacuum modular Hamiltonian is local~\cite{Casini:2017roe},
\beq
\label{E:nullK}
\hat K_\gamma=2\pi\int d^{d-2}y\int_{-\infty}^\infty du\,\big(u-\gamma(y)\big)\,T_{uu}\,,
\eeq
and the authors of~\cite{Casini:2023kyj} argue in their Sec.~5.1 that it keeps this form with a defect invariant under the boosts that preserve the null plane. Then $\hat K_0-\hat K_{\epsilon f}=2\pi\epsilon\,\cE[f]$, with $\cE[f]=\int d^{d-2}y\,f(y)\int du\,T_{uu}$. A term localized where the cut meets the defect, if there is one, cancels in this difference, since the two cuts agree near $y=0$. Hence $0\leq\cE[f]\leq Q$, and with \eqref{E:bE} this gives \eqref{E:detector}. The one input we have not derived is \eqref{E:nullK} for the vacuum of the theory with the defect.

\section{Details about our examples}\label{App:examples}

\subsection{Free scalar with a boundary}
Take a conformally coupled free scalar on $y\geq0$ with the Robin boundary condition $\partial_y\phi=m\phi$, $m>0$, imposed by the boundary mass term of the main text. The boundary-to-boundary propagator for $p$ is $D_m(p)=1/(|p|+m)$, or $D_m(R)=F(mR)/(2\pi R)$ with $F$ as in \eqref{E:robin}. The trace is $\theta=-\tfrac m2\phi_b^2$ up to an identity term, so $C(R)=\tfrac{m^2}2D_m(R)^2$, which gives \eqref{E:robin}. We can then obtain $b_Z(R)$ numerically, and $\Delta b$ analytically. Fourier transforming along the defect gives $\int d^2z\,|z|^2 D_m^2=\int\frac{d^2p}{(2\pi)^2}|\nabla_pD_m(p)|^2=\int\frac{d^2p}{(2\pi)^2}(|p|+m)^{-4}=\frac1{12\pi m^2}$, and so the known result $\Delta b=\tfrac18$. At large $x$, $F(x)=x^{-2}-9x^{-4}+O(x^{-6})$. At $mR=1$, $b_Z=0.0090429621$ and $b_E=0.0203335070$.

The null energy on a ray at $y$ in the state $|\psi_R\rangle$ is $h_R(y)=\tfrac{m^2D_m(R)}{4\pi}\int_0^\infty d\nu\,e^{-a\nu}|K_m(a/(2\nu);y,0)|^2$ with $a=R/2$ and $K_m$ the Robin heat kernel. It is non-negative, and by the semigroup property of the heat kernel $\int_0^\infty dy\,h_R=-m^2D_m(R)D_m'(R)=-C'(R)=\langle\psi_R|Q|\psi_R\rangle$. This implies that the bulk carries all of $Q$. Over all scales, we find numerically that detectors at $y<R/2$ collect $0.1027765=0.8222\,\Delta b$, along with $0.1249999$ for the whole bulk, against $\Delta b=\tfrac18$.

\subsection{Plane defect in the $O(N)$ model}
The $d=3$ critical $O(N)$ model at large $N$ has a line of conformal interfaces from the transparent interface at $\mu=\tfrac12$ to a pair of decoupled ordinary boundaries at $\mu=0$, and the interface flows slowly from the first to the second~\cite{Krishnan:2023cff}. Following~\cite{Krishnan:2023cff}, fold the theory and let $\mu$ label the large $N$ family of interfaces. The operator conjugate to $\mu$ is the boundary value of the symmetric Hubbard-Stratonovich field, normalized by the response of its one-point function to a change of $\mu$, and its two-point function gives $G^Z_{\mu\mu}=N\mu^2/(4\sin^2\pi\mu)+O(1)$. See Eqs.~(4.41)--(4.44) of~\cite{Krishnan:2023cff}. Their (3.32) gives the $\beta$ function for $\mu$ through the $1/N$ correction to the one-point function, $\dot\mu=-\beta^\mu=\tfrac{16}{3\pi^2N}(\mu^2-\tfrac14)\sin^2(\pi\mu)/\mu$. Then $db_Z/d\mu=-6\pi^2G^Z_{\mu\mu}\dot\mu=-8\mu(\mu^2-\tfrac14)$, which integrates to \eqref{E:ON}, with $b_{\rm UV}=0$ and $b_{\rm IR}=-\tfrac18$. Krishnan and Metlitski integrate the same quantity between the endpoints in their (4.38) and (4.45). The crossover from 10\% to 90\% of the loss takes $\ln(R_{0.9}/R_{0.1})=1.81N$.

\subsection{Pinning in the Gross-Neveu-Yukawa model}
In the conventions of~\cite{Diatlyk:2026gab} for the GNY model with $N$ Majorana fermions, the chiral endpoint is a pair of normal boundaries with $b=-N/8-9/16$ each, plus $N$ chiral Majorana fermions on the wall, which contribute $(c_L+c_R)/2=N/4$ to $b$. Along the line, on branch I of~\cite{Diatlyk:2026gab}, they find in their (D.31) that the $O(N^0)$ free energy on $\mathbb{H}^3$ obeys $\partial_\mu F_1=\tfrac43\mu(1+\mu)(1+2\mu)\ln R$, which with $F=-\tfrac b3\ln R$ gives $b(\mu)=-2\mu^2(1+\mu)^2$. They also find in (IV.6) that the metric is $G^Z_{\mu\mu}=N(1-4\mu^2)/(16\cos^2\pi\mu)$. Then $\partial_\mu b_Z=6\pi^2G^Z_{\mu\mu}\beta^\mu$, with $b_Z=b(\mu)$, gives the result~\eqref{E:GNYbeta} of the main text, $\beta^\mu=\partial_\mu b/(6\pi^2G^Z_{\mu\mu})$. Near $\mu=0$, $\beta^\mu=-32\mu/(3\pi^2N)$, and the large $N$ dimension $\Delta_\phi=1-32/(3\pi^2N)$~\cite{Iliesiu:2015qra} gives $\partial_y\phi$ the dimension $2-32/(3\pi^2N)$. Near $\mu=\tfrac12$, write $\epsilon=\tfrac12-\mu=\pi^2s^2/N$, as in (IV.2) of~\cite{Diatlyk:2026gab}, with $s$ the coupling of $\cO_e=(2N)^{-1/2}\sum_I(\psi^I_L+\psi^I_R)\chi^I$, of dimension $2+\gamma_\psi$. Then $G^Z_{\mu\mu}=N/(4\pi^2\epsilon)$ at leading order, so $G^Z_{ss}=1$, and $\beta^\epsilon=4\epsilon/N$, so $\beta_s=2s/N$ and $\gamma_\psi=2/N$. The singularity in $G^Z_{\mu\mu}$ at $\mu\to \tfrac12$ is consistent with that being a fixed point although $\partial_\mu b$ does not vanish there, as noted in~\cite{Diatlyk:2026gab}. 

\emph{Direct computation of $\beta^\mu$.} The large $N$ saddle of~\cite{Diatlyk:2026gab} gives $\beta^\mu$ without the local RG. Fold, and map the half-space to $\mathbb{H}^3$ with unit radius and Poincar\'e coordinate $z$, the distance from the defect. Weyl transform $\phi$ with its full dimension, so that its bulk anomalous dimension is not mistaken for running of $\mu$. Then the even combination of the scalar on the two sides has $\langle\phi_e\rangle=\sqrt2\mu$ as given in (IV.5) of~\cite{Diatlyk:2026gab}. At $O(N)$ its fluctuation has the quadratic action $\tfrac12\delta\phi_eK_+\delta\phi_e$, and on modes with $D\equiv-\nabla^2=1+\nu^2$ the kernel $K_+$ has the eigenvalue 
\beq
\rho_{K_+}(\nu)=\frac{N(4\mu^2+\nu^2)\sinh\pi\nu}{16\nu(\cosh\pi\nu-\cos2\pi\mu)}\,,
\eeq
given in (D.26) of~\cite{Diatlyk:2026gab}. It vanishes at $D=0$, and near $\nu=i$ it is $\tfrac{N\pi(1-4\mu^2)}{64\cos^2\pi\mu}D+O(D^2)$. With $\delta\phi_e=\sqrt2\delta\mu$, a slowly varying $\mu$ then has the effective action
\beq
\int d^3x\sqrt{g}\left(\frac{K_\mu}2(\partial\mu)^2+U_1(\mu)\right),
\eeq
with $K_\mu=N\pi(1-4\mu^2)/(32\cos^2\pi\mu)=\tfrac\pi2G^Z_{\mu\mu}$, and where $U_1=F_1/V_3$ is the $O(N^0)$ free energy per unit volume. Here $V_3$ is the renormalized volume of $\mathbb{H}^3$,  $V_3=-2\pi\ln R$, so that (D.31) gives $U_1'=-\tfrac{2}{3\pi}\mu(1+\mu)(1+2\mu)$. A running coupling is $\mu=\mu_*-\beta^\mu\ln(z/z_*)$. Since $D\ln z=2$ and $D^2\ln z=0$, only the coefficient of $D$ in $K_+$ enters, and the saddle equation $K_\mu D\mu+U_1'=0$ gives $\beta^\mu=U_1'/(2K_\mu)$, which agrees with the result \eqref{E:GNYbeta} presented in the main text. This computation shares its inputs with that one, since $6\pi U_1'=\partial_\mu b$ and $K_\mu=\tfrac\pi2G^Z_{\mu\mu}$. What it adds is the equation of motion of $\mu$. Through \eqref{E:metric} it fixes $b_Z=b(\mu)$, which is equivalent to \eqref{E:GNYbeta} and which slowness alone does not give.

\subsection{Probe branes}
\begin{figure}[t]
\includegraphics[width=\columnwidth]{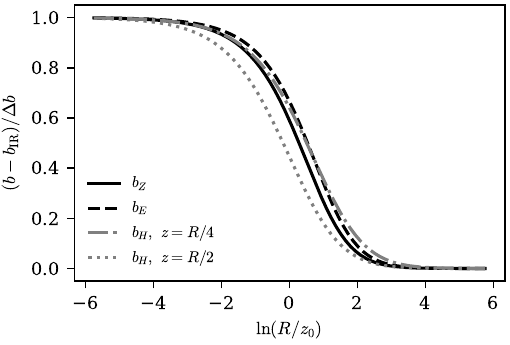}
\caption{The $b$-functions $b_Z$, $b_E$ and two versions of the holographic function $b_H$ along a classical probe-brane flow with $\Delta_-=\tfrac12$, normalized by $\Delta b$, against $R$ in units of the scale $z_0$ of the flow. One version of $b_H$ better matches $b_Z$ in the UV ($z=R/4$), and the other in the IR ($z=R/2$).}
\label{F:brane}
\end{figure}

Consider a defect dual to a probe brane along an AdS$_3$ slice of AdS$_{d+1}$, of codimension $d-2\geq2$ so that it does not bend, with worldvolume action $T\int\sqrt g\left(1+\tfrac12(\partial\vartheta)^2+V(\vartheta)\right)$ in units where the AdS radius is unity. At a fixed point $\vartheta$ is constant and $b=6\pi T(1+V)$~\cite{Graham:1999pm,Jensen:2018rxu}. We take $V=\tfrac12\cW'^2-2\cW$ with $\cW=\tfrac{\Delta_-}2\vartheta^2-\tfrac{g_4}4\vartheta^4$, for which we can analytically construct flows from $\vartheta=0$ to a minimum of $V$ driven by a relevant operator of dimension $2-\Delta_-$. We then computed $C$ from the fluctuations of $\vartheta$ about the classical solution. For $\Delta_-=0.3$, $0.5$ and $0.7$ the sum rule \eqref{E:sumrule} reproduces $\Delta b=3\pi T\Delta_-^2/g_4$ to $2\times10^{-7}$. From $C$ we obtained $b_Z$ and $b_E$ by \eqref{E:bZ} and \eqref{E:bE}. As functions of $R/z_0$ the ratios $(b_X-b_{IR})/\Delta b$ depend on neither $g_4$ nor $T$, and we plot them for $\Delta_-=\tfrac12$ in Fig.~\ref{F:brane}. With $z$ the radial coordinate of AdS, the radial evolution has its own monotonic function, $b_H(z)=6\pi T(1+V-\tfrac12(z\partial_z\vartheta)^2)$. Up to normalization it is minus the radial component of the worldvolume stress tensor, which is the holographic $g$-function of~\cite{Yamaguchi:2002pa} for an AdS$_3$ brane. It equals $b$ at fixed points and decreases with $z$ by the equation of motion. It is a different function from $b_Z$ and $b_E$, and no identification $z\propto R$ matches them in both the UV and the IR. Fig.~\ref{F:brane} shows two identifications, $z=R/4$ and $z=R/2$.

\section{Verification package}\label{App:checks}
Together with this manuscript we have posted a repository at \href{https://github.com/kristanj/metric-2d-defects}{\text{https://github.com/kristanj/metric-2d-defects}} with scripts that a reader, or an agent, can use to check each result that we derived, and an agent that answers questions about our work. Each script prints what it checks and stops with an error if a check fails, and \texttt{run\_all.py} runs them all in about twelve minutes. They need Python~3.11 or later with \texttt{sympy}, \texttt{numpy}, \texttt{scipy}, \texttt{mpmath} and \texttt{matplotlib}. Below, ``exact'' means symbolic algebra, or exact rational arithmetic on random data; numerical checks come with their accuracy. We follow the order of the manuscript.

\paragraph{The local RG.}
\begin{itemize}
\item The odd terms $\tilde\cA_1$ of Appendix~\ref{App:parity}, namely the integration by parts that shifts $\tilde\chi_{IJ}$, the consistency condition $\tilde\chi_{IJ}\beta^J=0$ once $\tilde w_I=0$, and the shift of $\tilde\chi_{IJ}$ by the counterterm, with three couplings (\texttt{parity\_odd.py}). Exact.
\item At a fixed point, the normal connection $A_b=\tfrac12\epsilon_{ij}\partial_jh_{ib}$ at first order in $h$, so that a constant rescaling misses $\epsilon^{ab}R^N_{ab}$ while the special conformal factor $2b_az^a$ does not, on a test $h$; the trace and the nonzero divergence of the odd structure for $\langle T_{ij}\rangle$, and the divergence of the odd contact term; and the bookkeeping of the Gaussian cross term that gives $\tilde b=-12iqV$ for the linear dilaton (\texttt{parity\_ward.py}). Exact.
\item The Weyl consistency conditions of \eqref{E:localRG}, namely that $\cA_1$, with the normalization of $\cB R_\Sigma$ in \eqref{E:A123}, gives \eqref{E:WZ}, that $\cA_3$ gives \eqref{E:normal}, and that the two do not mix. Exact, on conformally flat backgrounds with arbitrary dependence on $y$ to second order, with one and two normal directions (\texttt{general\_weyl\_wz.py}).
\item The Weyl variations of the $P^i{}_i$ counterterm and of the normal Hessian on the rescalings $e^{2\omega(z)}\delta_{\mu\nu}$, which give the shift $f_2\to f_2-\ell_2$; exact for $d=4$ (\texttt{counterterm\_check.py}).
\item The gradient formula \eqref{E:metric}, with $\chi^Z=\tfrac\pi2G^Z$, at linear order in conformal perturbation theory; exact (\texttt{curl\_cpt.py}). This tests the normalization that the contact identities give in general.
\item On the metrics \eqref{E:family}, $P_{ij}=P_{ai}=0$ and $P^a{}_a=\tfrac12R_\Sigma$ on $\Sigma$ for $d=3,4,5$ (\texttt{schouten\_family.py}); and on the metrics \eqref{E:family} the $P^i{}_i$ counterterm and the normal Hessian of $\hat\sigma$ vanish for $d=4$ (\texttt{counterterm\_check.py}). Exact.
\end{itemize}

\paragraph{Null momentum.}
\begin{itemize}
\item $\chi^E=\tfrac\pi2G^E$ given $\partial_R\langle I_R|J_R\rangle=-\langle I_R|Q|J_R\rangle$, $b_E$ in \eqref{E:bE}, $G^E$ at a fixed point, and $\Delta b$ as a weighted sum of null momenta; exact (\texttt{identities.py}).
\item That $\cL_\beta$ acts as $-R\partial_R$, so that $G^E=G^Z+\tfrac14\cL_\beta G^Z$, and \eqref{E:metric} in the scheme $E$, at the first two orders in conformal perturbation theory; exact (\texttt{curl\_checks2.py}).
\item The normalization of \eqref{E:detector}, since for the free scalar a detector covering the whole bulk collects $\Delta b$ (\texttt{robin\_detector.py}, below). We did not check the form \eqref{E:nullK} of the modular Hamiltonian with a defect, which we take from~\cite{Casini:2017roe,Casini:2023kyj}.
\end{itemize}

\paragraph{The curl.}
\begin{itemize}
\item The leading curl near a fixed point in conformal perturbation theory, for three couplings with random dimensions and OPE coefficients, with its antisymmetry, closure and uniqueness (\texttt{curl\_cpt.py}); the curl in the scheme $E$, its removal at first order by a counterterm linear in the couplings, and its near-marginal limit, proportional to $\zeta(3)$ as in~\cite{Freedman:2005wx} (\texttt{curl\_checks2.py}). Exact, except the near-marginal coefficient, to $2\times10^{-7}$ at $y\sim10^{-3}$, and the integrals of the first-order correlator, against direct integration to $6\times10^{-6}$ (\texttt{check\_P.py}).
\item That \eqref{E:killcurl} has a solution with symmetric $k_{IJ}$ order by order in the couplings, found by linear algebra through third order, for three couplings with random non-resonant dimensions and a random curl, and that the explicit $k_{IJ}=\partial_I\phi_J+\partial_J\phi_I$ of Appendix~\ref{App:details} solves it (\texttt{curl\_removal.py}). Exact.
\end{itemize}

\paragraph{Four-dimensional defects.}
\begin{itemize}
\item The metrics \eqref{E:family} and \eqref{E:family4d} solve $2\partial_\rho\Omega+\rho|\partial\Omega|^2=0$ through order $\rho^2$ and $\rho^4$. For a random four-dimensional $\gamma$ that is not conformally flat, and \eqref{E:FG} with one normal direction, $P_{rr}=P_{ra}=W_{rarb}=0$ on the defect, $P_{ab}$ and $W_{abcd}$ are those of $\gamma$, and $\nabla_r\nabla_rP_{rr}=0$, which fixes the trace of the $r^4$ term. The four-derivative scalars built from $P$ and $W$ that we tried do not depend on $N_{ab}$, while some components do. Exact (\texttt{modified\_weyl\_pe.py}, nine minutes).
\item On \eqref{E:family4d}, with one and two normal directions, the components of the bulk Schouten tensor and of its first two covariant derivatives with normal indices vanish on the defect or are intrinsic, and the Weyl parameter that moves within the family has vanishing normal Hessian and fourth normal derivative and intrinsic third derivatives. Exact (\texttt{modified\_weyl\_4d.py}).
\item We did not check \eqref{E:FG} for general $\gamma$ with two or more normal directions, or the reduction of each type B term of the four-dimensional defect anomaly to the Weyl-squared density.
\end{itemize}

\paragraph{Examples.}
\begin{itemize}
\item For the free scalar, $D_m(R)=F(mR)/(2\pi R)$, $\Delta b=\tfrac18$ by Parseval, and $b_E-b_Z$ in \eqref{E:robin} (\texttt{identities.py}); $b_Z(1)$ and $b_E(1)$ to $10^{-10}$, $b_Z(\infty)=b_{\rm IR}$, and $F$ at large $x$ (\texttt{robin\_numbers.py}); and the detector readings at $y<R/2$, stable to $10^{-8}$, and over the whole bulk, equal to $\Delta b$ to $2\times10^{-7}$ (\texttt{robin\_detector.py}).
\item For $O(N)$, $b_Z(\mu)$ in \eqref{E:ON} from the $G^Z_{\mu\mu}$ and $\beta^\mu$ of~\cite{Krishnan:2023cff}, exact, and $\ln(R_{0.9}/R_{0.1})=1.81N$ (\texttt{large\_n\_lines.py}).
\item For GNY, the beta function \eqref{E:GNYbeta} from the $b(\mu)$ and $G^Z_{\mu\mu}$ of~\cite{Diatlyk:2026gab}, its limits at $\mu=0$ and $\mu=\tfrac12$, and $G^Z_{\mu\mu}\simeq N/(4\pi^2\epsilon)$ (\texttt{large\_n\_lines.py}), and the direct computation from the large $N$ saddle, namely the expansion of $\rho_{K_+}$ at $\nu=i$, $K_\mu=\tfrac\pi2G^Z_{\mu\mu}$, $D\ln z=2$ on $\mathbb{H}^3$, $6\pi U_1'=\partial_\mu b$, and $\beta^\mu=U_1'/(2K_\mu)$ (\texttt{gny\_saddle.py}). Exact.
\item For probe branes with $\Delta_-=0.3$, $0.5$ and $0.7$, the spectral density of $\theta$, its power laws and its UV normalization against pure AdS$_3$, to $2\times10^{-6}$, and the sum rule against the on-shell $\Delta b$, to $2\times10^{-7}$ (\texttt{classical\_flow.py}); $b_Z$, $b_E$ and $b_H$ monotonic (\texttt{bfunctions.py}); Figs.~\ref{F:flows} and~\ref{F:brane} (\texttt{fig\_letter.py}).
\end{itemize}

\paragraph{Not checked by a script.} We used inputs from other papers as stated there, namely the contact identities of~\cite{Hartman:2026nqa} beyond conformal perturbation theory, $b_{\rm UV}$ and $b_{\rm IR}$ for the free scalar, $b=6\pi T(1+V)$ for the probe brane, the $O(N)$ and GNY data with the equation numbers of Appendix~\ref{App:examples}, $\Delta_\phi$ and $\gamma_\psi$. We did by hand the shifts under counterterms, which are standard; the odd geometric terms along a flow and the absence of an odd part of $\langle D^iD^j\rangle$, in Appendix~\ref{App:parity}; and the arguments we grade as arguments, namely the detector bound, the removal of the curl away from fixed points, and the reduction of the local RG for four-dimensional defects. Positivity for four-dimensional defects is a conjecture.

\bibliography{refs}

\end{document}